\documentclass[journal]{IEEEtran}
\usepackage{amsmath,amssymb,amsthm,bm}
\usepackage{enumitem}
\usepackage{graphicx}
\graphicspath{{figures/}}

\newtheorem{lemma}{Lemma}
\newtheorem{proposition}{Proposition}
\newtheorem{theorem}{Theorem}
\newtheorem{corollary}{Corollary}
\theoremstyle{remark}
\newtheorem{remark}{Remark}
\theoremstyle{definition}
\newtheorem{assumption}{Assumption}

\newcommand{\E}{\mathbb{E}}
\newcommand{\Real}{\mathbb{R}}
\newcommand{\CN}{\mathcal{CN}}
\newcommand{\Ns}{N_{\mathrm s}}
\newcommand{\Tp}{T_{\mathrm p}}
\newcommand{\Td}{T_{\mathrm d}}
\newcommand{\1}{\mathbb{1}}

\title{Distributed Joint Channel Estimation and Data Detection in Non-Coherent Noise-Modulated Sensor Networks via Diffusion Strategy}

\author{Razieh~Torkamani, \IEEEmembership{Member,~IEEE,}
Hadi Zayyani, \IEEEmembership{Member,~IEEE,}
Mohammad Salman, \IEEEmembership{Senior Member,~IEEE,} Felipe A. P. de Figueiredo, Rausley A. A. de Souza, \IEEEmembership{Senior Member,~IEEE},

\thanks{This work was partially merged by the xGMobile Project (XGM-AFCCT-2026-8-27-1) with resources from EMBRAPII/MCTI (052/2023 PPI IoT/Manufacturing 4.0), by CNPq (302085/2025-4, 306199/2025-4), FAPEMIG (APQ-03162-24, APQ-05305-23, PPE-00124-23, RED-00194-23), by RNP Grant No. 01245.020548/2021-07, under the Brazil 6G project, and by FINEP (nº 1060/2 contract 01.25.0883.00). We also acknowledge the support of ABRINT, MODIRUM/GESPI, and NIC.br.}

\thanks{R.~Torkamani is with the Department
of Electrical Engineering, Faculty of Engineering, Bu-Ali Sina University, Hamedan, Iran (e-mail: r.torkamani@basu.ac.ir).}
\thanks{H.~Zayyani, F. A. P. de Figueiredo and R. A. A. de Souza are with the National Institute of Telecommunications (Inatel), Santa Rita do Sapucaí, Brazil. (e-mail: hadi.zayyan@posdoc.inatel.br, felipe.figueiredo@inatel.br, rausley@inatel.br).}
\thanks{M.~Salman is with the College of Engineering and Technology, American University of the Middle East, Egaila, 54200, Kuwait (e-mail: mohammad.salman@aum.edu.kw).}
}

\begin{document}
\maketitle

\begin{abstract}
Noise communication, where information is carried by the power of random noise-like waveforms, is attractive for low-cost, low-power sensor and Internet-of-Things (IoT) nodes because it needs no carrier, no phase reference and no waveform synchronization. This paper considers a wireless sensor network in which every node simultaneously transmits its own binary data to its neighbors using noise-power modulation, and every node must detect the data of all its neighbors without knowing the link gains. We develop a non-coherent system model in which each node observes the sample power of the superposed received noise waveforms, whose exact distribution is Gamma. Based on this model, we formulate the joint estimation of the local link-power parameters and the detection of the neighbors' data as a distributed optimization problem with node-specific, partially overlapping unknowns coupled by consensus constraints on the shared bits. We solve it with an adapt-then-combine diffusion algorithm and analyze its convergence, bit error rate (BER) and complexity. In simulations with ten nodes, the algorithm lowers the BER of non-cooperative detection by two to three orders of magnitude and beats centralized zero-forcing detection when the number of samples per symbol is at most about 2000.
\end{abstract}

\begin{IEEEkeywords}
noise communication, noise modulation, wireless sensor networks, Internet of Things, diffusion strategy, distributed detection, non-coherent detection, joint channel estimation and data detection.
\end{IEEEkeywords}

\section{Introduction}
Wireless sensor networks (WSNs) and the Internet of Things (IoT) connect very large numbers of low-cost, energy-limited nodes, and every IoT device relies on sensors~\cite{jamshed2022}. Conventional carrier-based modulation requires oscillators, linear power amplifiers and carrier/phase synchronization, which raise the hardware cost and the energy consumption of such nodes. In noise communication, a bit is conveyed by selecting a noise-like waveform or its power level, and the receiver recovers it from second-order statistics (for example, the received power or a covariance). Such links are inherently spread-spectrum, need no phase information, and can be generated with very simple hardware, so they suit ultra-low-cost sensor and IoT nodes.

In sensor networks, inference is classically performed at a fusion center that collects the local decisions or measurements~\cite{viswanathan1997,chamberland2003,chen2006}. A fusion center, however, is a single point of failure and needs the data to be routed to it over possibly many hops, which is costly for energy-limited nodes. In-network processing avoids this: the nodes cooperate only with their neighbors, using consensus strategies~\cite{kar2009,braca2008,barbarossa2013,nurellari2016} or diffusion strategies~\cite{lopes2008diffusion,cattivelli2010diffusion,sayed2014adaptation,sayed2014proc}. Diffusion keeps adaptation and learning at every node, remains stable with constant step sizes, and has been shown to outperform consensus strategies for distributed estimation over adaptive networks~\cite{tu2012}. It has been developed for estimation and detection in sensor networks, including over wireless links with fading and channel-estimation errors~\cite{abdolee2015}, with one-bit messaging~\cite{marano2018}, for node-specific parameters~\cite{plata2015}, for robust and graph-based learning over sensor networks~\cite{hou2023} and for distributed one-bit compressed sensing~\cite{zayyani2016cl}. Distributed detection of intruders and other events, including fusion of the nodes' decisions, has also been studied in sensor networks~\cite{sharma2020,zayyani2016double}.

In all these works, the observation model is fixed and the nodes exchange the data over given links, or the links are modeled as noisy but known. A network of noise-modulating nodes is different: every node is simultaneously a transmitter and a receiver, all nodes transmit at the same time, each node hears the \emph{superposition} of the noise waveforms of its neighbors, and nobody knows the link gains in advance. Detecting a neighbor's bit is then a multiuser problem in which the unknown link gains and the unknown bits of several neighbors enter one scalar power measurement. A node acting alone can resolve its neighbors' bits only if the power levels produced by the different bit patterns are well separated, which fails as soon as the neighborhood is not very small. Since each bit is, however, heard by several nodes, which observe it with different weights, cooperation can resolve the ambiguity.

Noise modulation (NoiseMod), in which a bit selects the variance of a noise waveform, was formalized in~\cite{basar2023noise}, together with non-coherent and time-diversity variants and error analysis over AWGN and fading links.  The optimal detector is treated in~\cite{alshawaqfeh2024}. Later work added joint energy and information harvesting for IoT devices~\cite{yapici2025jeih}, ternary signaling with an intentional silent state~\cite{bilgin2026ternary}, on-off digital noise modulation~\cite{anjos2025}, spread-spectrum noise modulation with its receivers~\cite{zayyani2026ssnm}, channel estimation and data detection for MIMO noise communications~\cite{zayyani2026mimonoise}, and noise-domain non-orthogonal multiple access~\cite{yapici2025nd}. Several higher-order noise modulations have also appeared~\cite{ZayyWCL26}-\cite{Alsh26_IoT}, and a survey is available in~\cite{dasilva2025}. These works address a single link or a point-to-multipoint setting. The superposition of signals at a receiver is exploited by over-the-air computation~\cite{nazer2007computation}; here the superposition occurs in the power domain and is a nuisance to be resolved rather than a computation to be exploited. To the best of our knowledge, joint channel estimation and data detection in a network of simultaneously noise-modulating nodes, solved in a distributed way, has not been addressed.

In this paper, we propose that each node estimates its own link-power parameters locally from pilots, and that the nodes hearing the same transmitter exchange soft estimates of its bit with their neighbors through a diffusion strategy. Our contributions are:
\begin{enumerate}[label=(\roman*),leftmargin=*]
\item a non-coherent network model for simultaneous noise-power modulation with unknown link gains, residual self-interference and out-of-neighborhood interference, together with the exact (Gamma) distribution of the observed power and the cross-node covariance of the powers;
\item an identifiability analysis of the resulting bilinear estimation problem, showing that the bit-reflection ambiguity is removed by the non-negativity of the link powers;
\item a distributed formulation of joint channel estimation and data detection with node-specific, partially overlapping parameters and consensus constraints, and its relaxation to a problem suited to diffusion adaptation;
\item an adapt-then-combine diffusion algorithm with a normalized Fisher-scoring step, together with a convergence analysis (the recursion converges if and only if the link-power matrix is nonsingular, and its consensus limit is the centralized zero-forcing solution), an approximate BER, a Cram\'er--Rao bound for the local parameters and a complexity analysis;
\item simulations against five baselines, showing that the proposed scheme reduces the BER of non-cooperative detection by two to three orders of magnitude and outperforms centralized zero-forcing at moderate numbers of samples per symbol.
\end{enumerate}

The paper is organized as follows. Section~\ref{sec:model} presents the system model. Section~\ref{sec:problem} formulates the problem. Section~\ref{sec:algo} develops the diffusion algorithm and Section~\ref{sec:analysis} analyzes it. Section~\ref{sec:complexity} derives its computational complexity and compares it with the baselines, Section~\ref{sec:sim} presents the simulation results, and Section~\ref{sec:conclusion} concludes the paper.

\paragraph{Notation.} Bold lowercase letters denote vectors. $(\cdot)^{T}$ is the transpose, $\1\{\cdot\}$ the indicator function, $\CN(0,\sigma^2)$ the circularly symmetric complex Gaussian distribution, and $\mathrm{Gamma}(a,s)$ the Gamma distribution with shape $a$ and scale $s$.

\section{System Model}\label{sec:model}

\subsection{Network}
The network is an undirected connected graph $\mathcal{G}=(\mathcal{V},\mathcal{E})$ with $N=|\mathcal{V}|$ nodes. Two nodes $k$ and $l$ are neighbors, $(k,l)\in\mathcal{E}$, if they can hear each other. The neighborhood of node $k$, excluding itself, is $\mathcal{N}_k$, with $d_k=|\mathcal{N}_k|$ and $\mathcal{N}_k^{+}=\mathcal{N}_k\cup\{k\}$. Node $k$ is a \emph{listener} of every node $l\in\mathcal{N}_k$. For a transmitter $l$, the set of its listeners is $\mathcal{N}_l$. The \emph{overlap set} of two neighbors $k,m$ is
\begin{equation}
\mathcal{S}_{km}=\mathcal{N}_k\cap\mathcal{N}_m,
\end{equation}
that is, the common neighbors whose data both $k$ and $m$ can hear. Let $\mathcal{E}_l=\{(k,m)\in\mathcal{E}:\,k,m\in\mathcal{N}_l\}$ denote the edges between two listeners of $l$.

\subsection{Noise-power modulation}
Time is divided into symbol intervals $t=1,\dots,T$, each containing $\Ns$ complex baseband samples. In interval $t$, node $l$ transmits the bit $b_l(t)\in\{0,1\}$ by emitting a noise waveform $x_l[n;t]$, $n=1,\dots,\Ns$, with power $P_{b_l(t)}$:
\begin{equation}
\begin{gathered}
x_l[n;t]\sim\CN\big(0,P_{b_l(t)}\big),\\
0\le P_0<P_1,\quad \Delta P=P_1-P_0>0 .
\end{gathered}
\end{equation}
The waveforms of different nodes are independent noise sources, and the samples are independent over $n$ and $t$. The power levels $P_0,P_1$ are design parameters known to all nodes. Using two nonzero (or at least distinct) levels rather than on-off keying avoids confusing a transmitted ``0'' with the absence of a transmission. No node knows the waveform samples of any other node, so detection must rely on power only.

\subsection{Received signal}
All nodes transmit simultaneously and are full duplex. The received signal at node $k$ in interval $t$ is
\begin{equation}
\begin{split}
y_k[n;t]&=\sum_{l\in\mathcal{N}_k} h_{kl}\,x_l[n;t]
+ \underbrace{h_{kk}\,x_k[n;t]}_{\text{residual self-interf.}}\\
&\quad+ i_k[n;t] + w_k[n;t],
\end{split}
\label{eq:rx}
\end{equation}
where $h_{kl}\in\mathbb{C}$ is the unknown complex link gain from $l$ to $k$ with link power $g_{kl}=|h_{kl}|^2$, $h_{kk}$ models the residual self-interference after analog/digital cancellation, $i_k[n;t]\sim\CN(0,\iota_k)$ is the aggregate interference from nodes outside $\mathcal{N}_k$, and $w_k[n;t]\sim\CN(0,\sigma_k^2)$ is the receiver noise. Node $k$ knows its own bit $b_k(t)$ but not the waveform realization needed for coherent cancellation, so the self-interference term is retained, and its power $g_{kk}$ is an additional unknown. If self-interference is perfectly cancelled, $g_{kk}=0$.

\subsection{Observed power and its distribution}
Node $k$ computes the sample power
\begin{equation}
p_k(t)=\frac{1}{\Ns}\sum_{n=1}^{\Ns}|y_k[n;t]|^2 .
\end{equation}
Define the mean power
\begin{equation}
\mu_k(t)=\sigma_k^2+\iota_k+\sum_{l\in\mathcal{N}_k^{+}} g_{kl}\,P_{b_l(t)} .
\label{eq:mu_raw}
\end{equation}

\begin{lemma}\label{lem:gamma}
Conditioned on the bits and the link gains, $p_k(t)\sim\mathrm{Gamma}\big(\Ns,\;\mu_k(t)/\Ns\big)$, with
\begin{equation}
\E[p_k(t)]=\mu_k(t),\qquad \mathrm{Var}[p_k(t)]=\frac{\mu_k(t)^2}{\Ns},
\end{equation}
and the probability density
\begin{equation}
f\big(p\mid\mu\big)=\frac{(\Ns/\mu)^{\Ns}}{\Gamma(\Ns)}\,p^{\Ns-1}e^{-\Ns p/\mu},\quad p>0 .
\end{equation}
\end{lemma}
\begin{proof}
The terms in \eqref{eq:rx} are independent circularly symmetric Gaussian variables, so $y_k[n;t]\sim\CN(0,\mu_k(t))$ with $\mu_k(t)$ in \eqref{eq:mu_raw}, using $\E|h_{kl}x_l|^2=g_{kl}P_{b_l(t)}$. Hence $|y_k[n;t]|^2$ is exponentially distributed with mean $\mu_k(t)$, and the average of $\Ns$ independent such variables is Gamma with shape $\Ns$ and scale $\mu_k(t)/\Ns$.
\end{proof}

\begin{remark}[Dependence across nodes]\label{rem:dep}
Lemma~\ref{lem:gamma} gives the marginal law of each $p_k(t)$. The powers observed at different nodes are not independent, because nodes with common neighbors observe the same transmitted waveforms. For jointly circular Gaussian variables $\mathrm{Cov}(|a|^2,|b|^2)=|\E[ab^*]|^2$, hence, for $k\neq m$ and independent receiver noises and external interference,
\begin{equation}
\begin{gathered}
\mathrm{Cov}\big(p_k(t),p_m(t)\big)=\frac{|\rho_{km}(t)|^2}{\Ns},\\
\rho_{km}(t)=\sum_{l\in\mathcal{N}_k^+\cap\mathcal{N}_m^+}h_{kl}h_{ml}^*P_{b_l(t)} .
\end{gathered}
\end{equation}
A distributed algorithm cannot exploit this correlation without exchanging raw samples, so the cost used below is the sum of the marginal negative log-likelihoods of the nodes, which is a composite likelihood. Its minimizer is a consistent M-estimator, but it is not the exact maximum-likelihood estimator. The analysis in Section~\ref{sec:analysis} accounts for the cross-covariance.
\end{remark}

Since $P_{b}=P_0+\Delta P\, b$ for $b\in\{0,1\}$, the mean power is affine in the bits:
\begin{equation}
\mu_k(t)=c_k+\sum_{l\in\mathcal{N}_k^{+}}\theta_{kl}\,b_l(t),
\label{eq:mu}
\end{equation}
with
\begin{equation}
\theta_{kl}=\Delta P\,g_{kl}\ge 0,\qquad
c_k=\sigma_k^2+\iota_k+P_0\sum_{l\in\mathcal{N}_k^{+}}g_{kl}>0 .
\end{equation}
The offset $c_k$ collects everything that does not depend on the bits, including the receiver noise, the out-of-neighborhood interference and the contribution of the lower power level. Collecting the coefficients into
\begin{equation}
\begin{gathered}
\bm{\vartheta}_k=\big[c_k,\;\theta_{kk},\;\{\theta_{kl}\}_{l\in\mathcal{N}_k}\big]^{T}\in\Real^{d_k+2},\\
\bm{z}_k(t)=\big[1,\;b_k(t),\;\{b_l(t)\}_{l\in\mathcal{N}_k}\big]^{T},
\end{gathered}
\end{equation}
we obtain the compact form $\mu_k(t)=\bm{\vartheta}_k^{T}\bm{z}_k(t)$. In $\bm{z}_k(t)$ the entry $b_k(t)$ is known to node $k$, while the remaining $d_k$ entries are the unknown bits of its neighbors.

\subsection{Frame structure and assumptions}
A frame consists of $T=\Tp+\Td$ symbol intervals: a pilot phase $t\in\mathcal{T}_{\mathrm p}=\{1,\dots,\Tp\}$ in which all bits are known to the listeners (for example generated from a shared pseudo-random sequence per node), followed by a data phase $t\in\mathcal{T}_{\mathrm d}=\{\Tp+1,\dots,T\}$. We make the following assumptions.

\begin{assumption}[Synchronous symbols]\label{as:sync}
All nodes use the same symbol timing, so that each symbol interval at a receiver contains full symbols of all its neighbors. (Asynchronous timing is left for future work.)
\end{assumption}
\begin{assumption}[Block-constant links]\label{as:block}
The link gains $h_{kl}$ and the interference power $\iota_k$ are constant over a frame. Slow variations are handled by tracking $\bm{\vartheta}_k$ across frames.
\end{assumption}
\begin{assumption}[Data]\label{as:data}
The bits $b_l(t)$ are independent across nodes and time, and equiprobable.
\end{assumption}
\begin{assumption}[Reciprocity, optional]\label{as:recip}
$g_{kl}=g_{lk}$ for every $(k,l)\in\mathcal{E}$, hence $\theta_{kl}=\theta_{lk}$ when $\Delta P$ is common.
\end{assumption}
\begin{assumption}[Exchange link]\label{as:exch}
Neighboring nodes can exchange low-rate real-valued side information over a reliable control channel. A node $m$ sends to a neighbor $k$ only quantities associated with the overlap set $\mathcal{S}_{mk}$. Thus the message never contains the bit of its sender or of its receiver.
\end{assumption}
Assumption~\ref{as:exch} separates the data transmitted by noise modulation from the cooperation overhead: node $k$ never receives the bit of $l$ from the control channel when $l$ is the node being detected, only the opinions of the other listeners of $l$.

\section{Problem Formulation}\label{sec:problem}

\subsection{Local log-likelihood}
By Lemma~\ref{lem:gamma}, the negative log-likelihood of one power observation $p$ at node $k$, up to terms independent of the unknowns, is
\begin{equation}
\ell_k\big(\bm{\vartheta},\bm{z};p\big)=\Ns\left[\ln\big(\bm{\vartheta}^{T}\bm{z}\big)+\frac{p}{\bm{\vartheta}^{T}\bm{z}}\right].
\label{eq:nll}
\end{equation}
This is an Itakura--Saito-type divergence between the observed power and the model mean. For large $\Ns$, $p_k(t)$ is approximately Gaussian with mean $\mu_k(t)$ and variance $\mu_k(t)^2/\Ns$, and \eqref{eq:nll} is locally approximated by a weighted least-squares cost. The feasible set of the local parameters is
\begin{equation}
\Theta_k=\big\{\bm{\vartheta}\in\Real^{d_k+2}:\ c\ge c_{\min}>0,\ \theta_{kl}\ge 0\ \ \forall l\in\mathcal{N}_k^{+}\big\},
\end{equation}
which guarantees $\mu_k(t)>0$ for every bit pattern.

\subsection{Identifiability}
Because $p_k(t)$ depends on the unknowns only through $\mu_k(t)$, the unknowns $(\bm{\vartheta}_k,\{b_l(t)\}_{l\in\mathcal{N}_k})$ can be identified only up to transformations that leave $\mu_k(t)$ unchanged for all $t$.

\begin{proposition}\label{prop:flip}
For any parameter vector and bit pattern, the \emph{bit-reflection} map
\begin{equation}
\begin{gathered}
c_k'=c_k+\sum_{l\in\mathcal{N}_k}\theta_{kl},\\
\theta_{kl}'=-\theta_{kl},\quad
b_l'(t)=1-b_l(t),\quad l\in\mathcal{N}_k,
\end{gathered}
\end{equation}
(with $\theta_{kk}$ and $b_k$ unchanged) leaves $\mu_k(t)$ unchanged for all $t$. If $\bm{\vartheta}_k'\in\Theta_k$, then $\theta_{kl}=0$ for all $l\in\mathcal{N}_k$. Hence, when all neighbor links are active ($\theta_{kl}>0$), the reflection is excluded by the constraint $\bm{\vartheta}_k\in\Theta_k$ and the only residual symmetry of the likelihood is removed.
\end{proposition}
\begin{proof}
Substituting into \eqref{eq:mu},
\begin{align*}
\mu_k'&=c_k+\sum_{l\in\mathcal{N}_k}\theta_{kl}-\sum_{l\in\mathcal{N}_k}\theta_{kl}\big(1-b_l\big)+\theta_{kk}b_k\\
&=c_k+\sum_{l\in\mathcal{N}_k}\theta_{kl}b_l+\theta_{kk}b_k=\mu_k .
\end{align*}
The reflected coefficients satisfy $\theta_{kl}'=-\theta_{kl}\ge 0$ only if $\theta_{kl}\le 0$, that is $\theta_{kl}=0$, since $\theta_{kl}\ge0$.
\end{proof}

\begin{remark}
In a coherent system the corresponding sign ambiguity between a channel and its data has to be resolved by pilots or a phase convention. Here the positivity of the link powers resolves it automatically, and the scale of $\Delta P$ is absorbed into $\theta_{kl}$, so $\Delta P$ and $g_{kl}$ never have to be separated.
\end{remark}

\subsection{Pilot phase: local channel estimation}
Let $\bm{z}_k^{\mathrm p}(t)$, $t\in\mathcal{T}_{\mathrm p}$, be the known regressors and $\bm{Z}_k^{\mathrm p}\in\{0,1\}^{\Tp\times(d_k+2)}$ their stack. The local parameters are estimated by
\begin{equation}
\hat{\bm{\vartheta}}_k=\arg\min_{\bm{\vartheta}\in\Theta_k}\ \sum_{t\in\mathcal{T}_{\mathrm p}}\ell_k\big(\bm{\vartheta},\bm{z}_k^{\mathrm p}(t);p_k(t)\big).
\tag{P1}\label{P1}
\end{equation}
The pilot patterns must be designed so that $\bm{Z}_k^{\mathrm p}$ has full column rank $d_k+2$ (this requires $\Tp\ge d_k+2$), which holds with probability approaching one as $\Tp$ grows when the pilot bits are i.i.d.\ Bernoulli$(1/2)$. Problem~\eqref{P1} is local, so no cooperation is needed in the pilot phase. Under Assumption~\ref{as:recip}, the estimates of $\theta_{kl}$ and $\theta_{lk}$ can be averaged between the two neighbors as an optional refinement.

\subsection{Data phase: non-cooperative detection}
Define the local detection variable $\bm{b}^{(k)}(t)=\{b_l^{(k)}(t)\}_{l\in\mathcal{N}_k}\in\{0,1\}^{d_k}$, the estimate held by node $k$ of its neighbors' bits. Without cooperation, node $k$ solves for each $t\in\mathcal{T}_{\mathrm d}$
\begin{equation}
\hat{\bm{b}}^{(k)}(t)=\arg\min_{\bm{b}\in\{0,1\}^{d_k}}\ \ell_k\big(\hat{\bm{\vartheta}}_k,\bm{z}_k(b_k(t),\bm{b});p_k(t)\big).
\tag{P2}\label{P2}
\end{equation}
This is a threshold detector on a scalar statistic with $2^{d_k}$ hypotheses. Its performance is limited by the smallest separation between the achievable mean levels,
\begin{equation}
\delta_k=\min_{\bm{b}\neq\bm{b}'}\big|\textstyle\sum_{l\in\mathcal{N}_k}\theta_{kl}\,(b_l-b_l')\big|,
\end{equation}
relative to the observation standard deviation $\mu_k/\sqrt{\Ns}$. A node whose neighbors have similar link powers has a small $\delta_k$ (for example, two neighbors with equal $\theta$ cannot be told apart when exactly one of them transmits a ``1''), and the detection error then does not vanish even as $\Ns$ grows. This is the motivation for cooperation: the same bit $b_l$ also appears, with different weights, in the observations of the other listeners of $l$, which break these symmetries.

\subsection{Distributed joint estimation and detection}
We now couple the nodes. Node $k$ keeps its own copy $b_l^{(k)}(t)$ of the bit of each neighbor $l\in\mathcal{N}_k$. All listeners of $l$ should agree on $b_l(t)$, which is expressed by the consensus constraints over the edges of $\mathcal{E}_l$:
\begin{equation}
b_l^{(k)}(t)=b_l^{(m)}(t)\qquad\forall\,(k,m)\in\mathcal{E}_l,\ \forall l\in\mathcal{V},\ \forall t\in\mathcal{T}_{\mathrm d}.
\label{eq:cons}
\end{equation}
Constraint~\eqref{eq:cons} involves only pairs of neighbors $(k,m)$ and the entries $l\in\mathcal{S}_{km}$, in agreement with Assumption~\ref{as:exch}. When the subgraph induced by $\mathcal{N}_l$ is disconnected, \eqref{eq:cons} enforces agreement only within each connected component, and the remaining disagreement is a property of the topology rather than of the algorithm.

The \emph{joint} channel estimation and data detection problem over a frame is
\begin{equation}
\begin{aligned}
\min_{\{\bm{\vartheta}_k\},\{\bm{b}^{(k)}(t)\}}\ & \sum_{k=1}^{N}\Bigg[\sum_{t\in\mathcal{T}_{\mathrm p}}\ell_k\big(\bm{\vartheta}_k,\bm{z}_k^{\mathrm p}(t);p_k(t)\big)\\
&\quad+\sum_{t\in\mathcal{T}_{\mathrm d}}\ell_k\big(\bm{\vartheta}_k,\bm{z}_k(b_k(t),\bm{b}^{(k)}(t));p_k(t)\big)\Bigg]\\
\text{s.t.}\ \ & \bm{\vartheta}_k\in\Theta_k,\ \bm{b}^{(k)}(t)\in\{0,1\}^{d_k},\ \eqref{eq:cons}.
\end{aligned}
\tag{P3}\label{P3}
\end{equation}
The parameters $\bm{\vartheta}_k$ are node-specific and are not coupled across nodes (apart from the optional reciprocity coupling $\theta_{kl}=\theta_{lk}$ under Assumption~\ref{as:recip}, which involves only neighbors). The bits are node-specific but \emph{partially overlapping}: each bit $b_l$ appears in the vectors of all $d_l$ listeners of $l$.

\paragraph{Relaxation.}
Problem~\eqref{P3} is combinatorial. Relaxing the binary constraint to $\bm{b}^{(k)}(t)\in[0,1]^{d_k}$ gives
\begin{equation}
\min_{\{\bm{\vartheta}_k\in\Theta_k\},\{\bm{b}^{(k)}(t)\in[0,1]^{d_k}\}}\ \sum_{k=1}^{N}J_k\big(\bm{\vartheta}_k,\bm{b}^{(k)}\big)
\quad\text{s.t. \eqref{eq:cons}},
\tag{P4}\label{P4}
\end{equation}
where $J_k$ is the bracket in \eqref{P3}. The gradient of the data-phase term with respect to a neighbor bit is
\begin{equation}
\frac{\partial \ell_k}{\partial b_l^{(k)}}=\Ns\,\theta_{kl}\,\frac{\mu_k-p_k}{\mu_k^2},\qquad l\in\mathcal{N}_k,
\label{eq:grad}
\end{equation}
which vanishes when the model mean matches the observed power. Moreover $\ell_k$ is convex in $\mu_k$ whenever $\mu_k<2p_k$, and since $\E[p_k]=\mu_k$ the cost is convex in a neighborhood of the true bit pattern. The local gradients~\eqref{eq:grad} are the quantities adapted at each node in the diffusion step, and the consensus constraints~\eqref{eq:cons} are enforced through the combination step over the overlap sets $\mathcal{S}_{km}$. A final threshold at $1/2$ maps the relaxed solution back to $\{0,1\}$.

\subsection{Performance criteria and benchmarks}
We evaluate a distributed solution by the average bit error rate over all (listener, transmitter) pairs,
\begin{equation}
\mathrm{BER}=\frac{1}{\Td\sum_{k}d_k}\sum_{k=1}^{N}\sum_{l\in\mathcal{N}_k}\sum_{t\in\mathcal{T}_{\mathrm d}}\Pr\big[\hat b_l^{(k)}(t)\neq b_l(t)\big],
\end{equation}
and by the normalized mean-square error of the link parameters,
\begin{equation}
\mathrm{NMSE}_{\vartheta}=\frac{1}{N}\sum_{k=1}^{N}\frac{\E\|\hat{\bm{\vartheta}}_k-\bm{\vartheta}_k\|^2}{\|\bm{\vartheta}_k\|^2}.
\end{equation}
Two benchmarks bracket the performance:
\begin{itemize}[leftmargin=*]
\item \emph{Non-cooperative:} each node solves \eqref{P1} and \eqref{P2} on its own, with no exchange.
\item \emph{Centralized:} a fusion center that knows all power observations and all parameters solves the joint network-level composite-likelihood problem (the sum of the local costs, which coincides with the exact maximum-likelihood problem only if the power observations were independent across nodes)
\begin{equation}
\hat{\bm{b}}(t)=\arg\min_{\bm{b}\in\{0,1\}^{N}}\ \sum_{k=1}^{N}\ell_k\big(\bm{\vartheta}_k,\bm{z}_k(\bm{b});p_k(t)\big),
\tag{P5}\label{P5}
\end{equation}
which has $N$ binary unknowns and $N$ scalar observations per symbol interval and is exponential in $N$ in general.
\end{itemize}
The aim of the proposed diffusion scheme is to approach \eqref{P5} while using only neighbor-to-neighbor exchanges of soft estimates of overlapping bits, with low complexity per node.

\begin{remark}[Identifiability of the network problem]
In \eqref{P5} the number of unknowns per symbol interval equals the number of observations, so a solution exists only if the matrix $\bm{\Xi}=[\theta_{kl}]$ (zero diagonal), has enough rank for the bit patterns to be separable. This depends on both the link powers and the graph, and highly symmetric topologies with equal link powers can be degenerate. A condition on $\mathcal{G}$ and on $\{\theta_{kl}\}$ under which the network-level problem is well posed is derived in Section~\ref{sec:analysis}.
\end{remark}

\section{Diffusion-Based Distributed Joint Estimation and Detection}\label{sec:algo}
This section solves the relaxed problem~\eqref{P4} with an adapt-then-combine (ATC) diffusion strategy. The bits change from symbol to symbol, whereas the observation $p_k(t)$ is fixed within a symbol interval. Detection is therefore carried out, for each symbol, by $I$ diffusion iterations on the fixed observation, while the channel parameters are refined across symbols.

\subsection{Local adaptation}
Fix a symbol interval and drop the time index. At node $k$ let $\mathbf{a}_k=[\theta_{kl}]_{l\in\mathcal{N}_k}\in\Real^{d_k}$ be the neighbor part of $\bm{\vartheta}_k$, let $r_k=c_k+\theta_{kk}b_k$ be the part of the mean power that is known to the node once $\bm{\vartheta}_k$ is, and let $\bm{\beta}^{(k)}\in[0,1]^{d_k}$ be the current soft estimate of the neighbors' bits, so that $\hat\mu_k(\bm\beta)=\hat r_k+\hat{\mathbf{a}}_k^T\bm\beta$. By~\eqref{eq:grad}, the gradient of the local cost is $\nabla_{\bm\beta}\ell_k=\Ns(\hat\mu_k-p_k)\,\hat{\mathbf{a}}_k/\hat\mu_k^2$. The Fisher information of the observation with respect to $\bm\beta$ is the rank-one matrix $\Ns\,\hat{\mathbf{a}}_k\hat{\mathbf{a}}_k^T/\mu_k^2$, and the Fisher-scoring (pseudo-inverse) step reduces to the normalized update
\begin{equation}
\bm\psi^{(k)}=\mathcal{P}_{[0,1]}\!\left[\bm\beta^{(k)}-\eta\,\frac{\hat\mu_k(\bm\beta^{(k)})-p_k}{\|\hat{\mathbf{a}}_k\|^2+\xi}\,\hat{\mathbf{a}}_k\right],
\label{eq:adapt}
\end{equation}
where $\eta\in(0,2)$ is the step size, $\xi>0$ is a small regularizer, and $\mathcal{P}_{[0,1]}$ is the entrywise projection onto $[0,1]$. The Gamma weight $1/\mu_k^2$ cancels, so~\eqref{eq:adapt} is a normalized-LMS step whose stability does not depend on the unknown power level.

Because the step is along $\hat{\mathbf{a}}_k$, node $k$ alone can correct only the scalar combination $\hat{\mathbf{a}}_k^T\bm\beta^{(k)}$ and leaves the other $d_k-1$ directions unchanged. This is the local ambiguity of~\eqref{P2}. The missing information is supplied by the combination step, because the other listeners of the same bit observe it with different weights.

\subsection{Combination over the overlap sets}
For a transmitter $l$, its listeners $\mathcal{N}_l$ form the subgraph $\mathcal{G}_l=(\mathcal{N}_l,\mathcal{E}_l)$. Let $n_k^{l}=|\mathcal{N}_k\cap\mathcal{N}_l|$ be the degree of listener $k$ in $\mathcal{G}_l$. The Metropolis weights of bit $l$ are
\begin{equation}
\begin{gathered}
c^{(l)}_{mk}=\frac{1}{1+\max\{n^l_k,\,n^l_m\}}\ \ \big((k,m)\in\mathcal{E}_l\big),\\
c^{(l)}_{kk}=1-\sum_{m:(k,m)\in\mathcal{E}_l}c^{(l)}_{mk}.
\end{gathered}
\label{eq:weights}
\end{equation}
The matrix $C^{(l)}=[c^{(l)}_{mk}]$ is symmetric, doubly stochastic and has a strictly positive diagonal, so its eigenvalues lie in $(-1,1]$, and the eigenvalue $1$ is simple on each connected component of $\mathcal{G}_l$. The weights need only local degree information (this is the Metropolis rule used for distributed averaging~\cite{xiao2004}). Node $k$ combines, for each neighbor bit $l$, the entry $l$ of the vectors $\bm\psi^{(m)}$ of those neighbors that also hear $l$:
\begin{equation}
\begin{gathered}
\beta^{(k)}_l\leftarrow\sum_{m\in\mathcal{C}_{k,l}}c^{(l)}_{mk}\,\psi^{(m)}_l,\\
\mathcal{C}_{k,l}=\{k\}\cup\{m\in\mathcal{N}_k:\ l\in\mathcal{N}_m\}.
\end{gathered}
\label{eq:combine}
\end{equation}
The message from $m$ to $k$ contains only the entries indexed by $\mathcal{S}_{km}$, in agreement with Assumption~\ref{as:exch}.

\subsection{Algorithm}
The overall algorithm is as follows:

\begin{center}
\fbox{\begin{minipage}{0.94\linewidth}
\small
\textbf{Algorithm 1:} Diffusion detection with channel tracking (node $k$)\\[2pt]
\textbf{Input:} $\hat{\bm\vartheta}_k$ from~\eqref{P1}; weights~\eqref{eq:weights}; $\eta,\gamma,\xi,I$.\\
\textbf{For} each data symbol $t\in\mathcal{T}_{\mathrm d}$:
\begin{enumerate}[leftmargin=14pt,itemsep=1pt,topsep=2pt]
\item Initialize $\beta^{(k),0}_l=1/2$ for all $l\in\mathcal{N}_k$.
\item For $i=0,\dots,I-1$:
 \begin{enumerate}[label=(\alph*),leftmargin=14pt,itemsep=1pt,topsep=1pt]
 \item \emph{Adapt:} compute $\bm\psi^{(k),i}$ from~\eqref{eq:adapt} with $\bm\beta^{(k),i}$ and $p_k(t)$.
 \item \emph{Exchange:} send $\psi^{(k),i}_l$, $l\in\mathcal{S}_{km}$, to each neighbor $m\in\mathcal{N}_k$, and receive $\psi^{(m),i}_l$.
 \item \emph{Combine:} compute $\bm\beta^{(k),i+1}$ from~\eqref{eq:combine}.
 \end{enumerate}
\item \emph{Decide:} $\hat b^{(k)}_l(t)=\1\{\beta^{(k),I}_l>1/2\}$, $l\in\mathcal{N}_k$.
\item \emph{Track:} with $\hat{\bm z}_k=[1,\,b_k(t),\,\hat{\bm b}^{(k)}(t)^T]^T$,
\[
\hat{\bm\vartheta}_k\leftarrow\mathcal{P}_{\Theta_k}\!\Big[\hat{\bm\vartheta}_k-\gamma\,\frac{\hat{\bm\vartheta}_k^T\hat{\bm z}_k-p_k(t)}{\|\hat{\bm z}_k\|^2+\xi}\,\hat{\bm z}_k\Big].
\]
\end{enumerate}
\end{minipage}}
\end{center}

\subsection{Channel tracking}
Step~4 of Algorithm~1 is a decision-directed Fisher-scoring update of the local parameters, obtained like~\eqref{eq:adapt} from $\nabla_{\bm\vartheta}\ell_k=\Ns(\mu_k-p_k)\bm z_k/\mu_k^2$ and the information matrix $\Ns\bm z_k\bm z_k^T/\mu_k^2$, with step $\gamma\in(0,1]$. The pilot-based estimate from~\eqref{P1} initializes the recursion, and the pilot estimator together with the tracking step realizes the joint estimation and detection scheme of~\eqref{P4}. Wrong decisions bias the tracking update, so a small $\gamma$ is used, and its effect is assessed numerically. Under Assumption~\ref{as:recip} the entries $\hat\theta_{kl}$ and $\hat\theta_{lk}$ can in addition be averaged between the two neighbors, with a common $\Delta P$.

\subsection{Complexity and communication}
Per symbol, node $k$ performs $I$ iterations, each costing $O(d_k)$ operations for the adaptation and $O\big(\sum_{m\in\mathcal{N}_k}|\mathcal{S}_{km}|\big)$ for the combination, and transmits $|\mathcal{S}_{km}|$ real numbers to each neighbor $m$. The memory is $O(d_k)$. Only soft bits of the overlap entries are exchanged, never raw samples, so the traffic is independent of $\Ns$ and of the network size $N$, in contrast with forwarding the measurements to a fusion center.

\section{Performance Analysis}\label{sec:analysis}
Fix a data symbol interval with true bit vector $\bm b=(b_l)_{l\in\mathcal{V}}$ and let $v_k=p_k-\mu_k$ be the observation error at node $k$. By Lemma~\ref{lem:gamma} and the remark following it, $\E[v_k]=0$ and, for large $\Ns$, the vector $\bm v=(v_k)_k$ is approximately Gaussian with covariance $\bm\Gamma/\Ns$, where $\Gamma_{kk}=\mu_k^2$ and $\Gamma_{km}=|\rho_{km}|^2$.

\subsection{Local parameter estimation}
\begin{proposition}[Cram\'er--Rao bound]\label{prop:crb}
Consider the pilot phase with known regressors $\bm z_k(t)$ and $\bm\vartheta_k$ in the interior of $\Theta_k$. Any unbiased estimator of $\bm\vartheta_k$ based on $\{p_k(t)\}_{t\in\mathcal{T}_{\mathrm p}}$ has covariance bounded below by $\bm J_k^{-1}$, where
\begin{equation}
\bm J_k=\sum_{t\in\mathcal{T}_{\mathrm p}}\frac{\Ns}{\mu_k(t)^2}\,\bm z_k(t)\bm z_k(t)^T .
\end{equation}
$\bm J_k$ is invertible if and only if $\bm Z_k^{\mathrm p}$ has full column rank. Under standard regularity conditions, the maximum-likelihood estimator~\eqref{P1} is consistent and asymptotically efficient as $\Tp\to\infty$.
\end{proposition}
\begin{proof}
The observations are independent across $t$ and $p_k(t)\sim\mathrm{Gamma}(\Ns,\mu_k(t)/\Ns)$. For this density, $\partial\ln f/\partial\mu=\Ns(p-\mu)/\mu^2$, so the Fisher information about $\mu$ is $\Ns^2\mathrm{Var}[p]/\mu^4=\Ns/\mu^2$. The chain rule with $\partial\mu_k/\partial\bm\vartheta_k=\bm z_k$ gives $\bm J_k$~\cite{kay1993}.
\end{proof}

\subsection{Convergence and identifiability of the diffusion recursion}
We analyze the linearized recursion obtained with perfect parameters ($\hat{\bm\vartheta}_k=\bm\vartheta_k$), $\xi=0$ and without the box projection. The projection can only reduce the Euclidean distance to the true bit vector in each adaptation step, since the box contains it, but it is not modeled in what follows.

Let $e^{(k)}_l=\beta^{(k)}_l-b_l$ and stack all $M=\sum_k d_k$ copies into $\bm e_i\in\Real^{M}$. With $\hat{\bm\vartheta}_k=\bm\vartheta_k$ one has $\hat\mu_k(\bm\beta^{(k)})-p_k=\mathbf{a}_k^T\bm e^{(k)}-v_k$, and the recursion~\eqref{eq:adapt}, \eqref{eq:combine} reads
\begin{equation}
\bm e_{i+1}=\mathcal{C}\big[(\bm I-\eta\bm Q)\bm e_i+\eta\bm w\big]=:\mathcal{T}\bm e_i+\eta\,\mathcal{C}\bm w,
\label{eq:err}
\end{equation}
where $\bm Q=\mathrm{blkdiag}_k\big(\mathbf{a}_k\mathbf{a}_k^T/\|\mathbf{a}_k\|^2\big)$ is an orthogonal projector, $\bm w=\big(v_k\mathbf{a}_k/\|\mathbf{a}_k\|^2\big)_k$ is constant during the inner iterations because the observation is fixed, and $\mathcal{C}$ is the combination matrix with entries $[\mathcal{C}]_{(k,l),(m,l)}=c^{(l)}_{mk}$. Since the $C^{(l)}$ are symmetric, $\mathcal{C}$ is symmetric. Write $\mathcal{L}=\bm I-\mathcal{C}$, let $\lambda_+$ be its smallest positive eigenvalue, and let $\bm E\in\{0,1\}^{M\times N}$ have entries $[\bm E]_{(k,l),l'}=\1\{l=l'\}$. Define the link-power matrix $\bm\Xi\in\Real^{N\times N}$ by $\Xi_{kl}=\theta_{kl}$ for $l\in\mathcal{N}_k$ and $\Xi_{kl}=0$ otherwise (zero diagonal), and $\bm D=\mathrm{diag}(\|\mathbf{a}_k\|)_k$.

\begin{assumption}[Locally connected listeners]\label{as:local}
For every transmitter $l$ the subgraph $\mathcal{G}_l$ of its listeners is connected.
\end{assumption}
Under Assumption~\ref{as:local}, $\ker\mathcal{L}$ equals the consensus subspace $\mathrm{range}(\bm E)$, in which all listeners of a bit hold the same value. A direct computation gives
\begin{equation}
\bm E^T\bm Q\bm E=\bm\Xi^T\bm D^{-2}\bm\Xi,\qquad \bm E^T\bm w=\bm\Xi^T\bm D^{-2}\bm v,
\label{eq:EQE}
\end{equation}
because $\mathbf{a}_k^T(\bm E\bm\epsilon)^{(k)}=(\bm\Xi\bm\epsilon)_k$ for any $\bm\epsilon\in\Real^N$.

\begin{proposition}[Convergence]\label{prop:conv}
Let Assumption~\ref{as:local} hold and $\eta\in(0,2)$. Then $\rho(\mathcal{T})<1$ if and only if $\bm\Xi$ is nonsingular. In that case the recursion~\eqref{eq:err} converges geometrically, from any initialization, to the unique fixed point $\bm e_\infty=(\bm I-\mathcal{T})^{-1}\eta\,\mathcal{C}\bm w$. If $\bm\Xi$ is singular, $\mathcal{T}$ has the eigenvalue $1$, and errors along the null directions neither decay nor grow.
\end{proposition}
\begin{proof}
For $\eta\in(0,2)$, $\|\bm I-\eta\bm Q\|\le1$ with $(\bm I-\eta\bm Q)\bm e=\bm e$ exactly when $\bm Q\bm e=\bm 0$, and $\|\mathcal{C}\|\le1$ with $\mathcal{C}\bm e=\bm e$ exactly when $\bm e\in\ker\mathcal{L}$, since $\mathcal{C}$ has no eigenvalue $-1$. If $\bm\Xi\bm\epsilon=\bm 0$ for some $\bm\epsilon\neq\bm 0$, then $\bm e=\bm E\bm\epsilon$ satisfies $\bm Q\bm e=\bm 0$ and $\mathcal{C}\bm e=\bm e$, so $\mathcal{T}\bm e=\bm e$. Conversely, let $\mathcal{T}\bm e=\lambda\bm e$ with $|\lambda|=1$. Then $\|\bm e\|=\|\mathcal{C}(\bm I-\eta\bm Q)\bm e\|\le\|(\bm I-\eta\bm Q)\bm e\|\le\|\bm e\|$, which forces $\bm Q\bm e=\bm 0$ and then $\mathcal{C}\bm e=\bm e$, hence $\bm e=\bm E\bm\epsilon$ and, by $\bm Q\bm e=\bm 0$, $\bm\Xi\bm\epsilon=\bm 0$. If $\bm\Xi$ is nonsingular this gives $\bm e=\bm 0$, a contradiction.
\end{proof}

\begin{theorem}[Fixed point and consensus limit]\label{thm:fp}
Under the conditions of Proposition~\ref{prop:conv} with $\bm\Xi$ nonsingular, and for sufficiently small $\eta$, the fixed point satisfies
\begin{equation}
\big\|\bm e_\infty-\bm E\bm\epsilon^\star\big\|=O\!\big(\eta/\lambda_+\big),\qquad \bm\epsilon^\star=\bm\Xi^{-1}\bm v .
\end{equation}
Thus all listeners of bit $l$ end, up to $O(\eta)$, with the same estimate $b_l+\epsilon^\star_l$, which is the centralized least-squares (zero-forcing) solution of the linear system $\bm p-\bm r=\bm\Xi\bm b+\bm v$.
\end{theorem}
\begin{proof}[Proof sketch]
The fixed point satisfies $\mathcal{L}\bm e_\infty=\eta(\bm I-\mathcal{L})(\bm w-\bm Q\bm e_\infty)$. Left-multiplying by $\bm E^T$ and using $\bm E^T\mathcal{L}=\bm 0$ gives exactly $\bm E^T\bm Q\bm e_\infty=\bm E^T\bm w$. Decompose $\bm e_\infty=\bm E\bm\epsilon+\bm e_\perp$ with $\bm e_\perp\perp\mathrm{range}(\bm E)$. The first relation gives $\bm\epsilon=\bm\epsilon^\star-(\bm E^T\bm Q\bm E)^{-1}\bm E^T\bm Q\bm e_\perp$ by~\eqref{eq:EQE}, where $(\bm E^T\bm Q\bm E)^{-1}\bm E^T\bm w=\bm\Xi^{-1}\bm v$. The second gives $\|\bm e_\perp\|\le(\eta/\lambda_+)\big(\|\bm w\|+\|\bm Q\bm e_\infty\|\big)$. For $\eta$ small enough the terms in $\bm e_\perp$ can be absorbed, which yields $\|\bm e_\perp\|=O(\eta/\lambda_+)$ and then the claim.
\end{proof}

\begin{corollary}[Approximate BER]\label{cor:ber}
Under the Gaussian approximation of $\bm v$ and as $\eta\to0$, $\bm\epsilon^\star\sim\mathcal{N}(\bm 0,\bm\Sigma)$ with $\bm\Sigma=\Ns^{-1}\bm\Xi^{-1}\bm\Gamma\bm\Xi^{-T}$. Thresholding at $1/2$ gives, for every listener of bit $l$,
\begin{equation}
\mathrm{BER}_l\approx Q\!\left(\frac{1}{2\sigma_l}\right),\qquad \sigma_l^2=\Sigma_{ll}.
\end{equation}
If the cross-node covariances in $\bm\Gamma$ are neglected, $\sigma_l^2=\Ns^{-1}\sum_k[\bm\Xi^{-1}]_{lk}^2\mu_k^2$. The network-average BER is $\sum_l d_l\,\mathrm{BER}_l/\sum_k d_k$, averaged over the bit patterns that determine $\mu_k$ and $\bm\Gamma$.
\end{corollary}
The BER decays as $Q(c\sqrt{\Ns})$, and the noise amplification is governed by $\|\bm\Xi^{-1}\|$, as in a zero-forcing detector. The result describes the unprojected linear recursion in the strong-consensus limit, so it is an approximation to be compared with simulations. The box constraint and the Gamma-weighted costs can only help the actual algorithm.

\begin{remark}[Effect of channel-estimation errors]
Let $\hat{\bm\Xi}$ be the matrix built from $\hat\theta_{kl}$, $\Delta\bm\Xi=\hat{\bm\Xi}-\bm\Xi$ and $\Delta r_k=\hat r_k-r_k$. In the consensus limit the residuals vanish, $\hat{\bm\Xi}\hat{\bm b}=\bm p-\hat{\bm r}$, so
\begin{equation}
\hat{\bm b}-\bm b=\hat{\bm\Xi}^{-1}\big(\bm v-\Delta\bm r-\Delta\bm\Xi\,\bm b\big).
\end{equation}
Estimation errors thus act as an additional, bit-dependent disturbance amplified by $\hat{\bm\Xi}^{-1}$. By Proposition~\ref{prop:crb} their covariance decreases with $\Tp$ and $\Ns$, so a longer pilot phase reduces this term.
\end{remark}

\begin{remark}[Graph and link-power conditions]
For generic (algebraically independent) link powers, the Leibniz expansion shows that $\det\bm\Xi\neq0$ if and only if $\mathcal{G}$ has a spanning subgraph whose components are single edges or cycles, that is, a fixed-point-free permutation supported on the edges. For reciprocal links, the monomials of distinct such permutations coincide only for a cycle and its reversal, which have the same sign, so no cancellation occurs. A graph with an isolated pendant structure, for example a star with three or more leaves, violates this condition. Equal link powers can also make $\bm\Xi$ singular on symmetric topologies, since the adjacency matrix of the $4$-cycle is singular, which is why the statements above are for generic powers.
\end{remark}

\begin{remark}[Disconnected listener subgraphs]
If some $\mathcal{G}_l$ is disconnected, the consensus subspace contains one free scalar per component. The corresponding null space of the linearized recursion is then larger, and the unprojected linear recursion no longer determines the bits. In that regime the binary constraint and the thresholding carry part of the identification, and the performance has to be assessed numerically.
\end{remark}

\begin{remark}[Convergence rate]
To first order in $\eta$ the slow modes of $\mathcal{T}$ lie in $\mathrm{range}(\bm E)$ and evolve as $\bm\epsilon\leftarrow(\bm I-\eta\,\mathrm{diag}(d_l)^{-1}\bm\Xi^T\bm D^{-2}\bm\Xi)\bm\epsilon$, so $\rho(\mathcal{T})\approx1-\eta\,\lambda_{\min}\big(\mathrm{diag}(d_l)^{-1}\bm\Xi^T\bm D^{-2}\bm\Xi\big)$. Larger step sizes speed up convergence, within $\eta<2$, but increase the $O(\eta)$ bias of Theorem~\ref{thm:fp}.
\end{remark}

\section{Computational Complexity}\label{sec:complexity}
We count real floating-point operations (addition, multiplication, division and logarithm count as one flop each) and scalars exchanged. For node $k$ let $d_k=|\mathcal{N}_k|$ and let $e_k$ be the number of edges among its neighbors, so that $e_k=(\bm A^3)_{kk}/2$ is the number of triangles through $k$, and $e_k\le d_k(d_k-1)/2$. The overlap sets satisfy $\sum_{m\in\mathcal{N}_k}|\mathcal{S}_{km}|=2e_k$.

\subsection{Proposed scheme}
\emph{Detection.} In one iteration, the adaptation~\eqref{eq:adapt} costs $6d_k+3$ flops (a dot product, the normalized error, the update and the clipping), and the combination~\eqref{eq:combine} costs $2\sum_{l\in\mathcal{N}_k}|\mathcal{C}_{k,l}|=2(d_k+2e_k)$ flops. Hence, per node and data symbol,
\begin{equation}
F_{\mathrm{ATC}}(k)=I\,(8d_k+4e_k+3)=O\!\big(I\,d_k^2\big),
\label{eq:flopsatc}
\end{equation}
which is $O(I\,d_k)$ when the neighborhoods are sparse. The node stores $O(d_k+e_k)$ words (parameters, soft bits and combination weights). In each iteration it sends $|\mathcal{S}_{km}|$ scalars to each neighbor $m$, that is
\begin{equation}
M_{\mathrm{ATC}}(k)=2\,I\,e_k
\label{eq:msgatc}
\end{equation}
scalars per symbol. Neither \eqref{eq:flopsatc} nor \eqref{eq:msgatc} depends on the network size $N$ or on the number of samples $\Ns$ (the sample power is a sufficient statistic), so the per-node load is set by the local density only.

\emph{Channel estimation.} The pilot estimator~\eqref{P1} is an iteratively re-weighted non-negative least-squares problem with $q_k=d_k+2$ unknowns. One active-set pass costs $O(\Tp q_k^2+q_k^3)$, and there are $n_{\mathrm{rw}}+1$ solves, so the cost per frame is $O\big(n_{\mathrm{rw}}\,q_k(\Tp q_k^2+q_k^3)\big)$ in the worst case, when the number of passes is $q_k$. It is paid once per frame and is local. The tracking step of Algorithm~1 costs $6(d_k+2)=O(d_k)$ per symbol and sends no messages.

\subsection{Baselines}
\emph{Local ML} enumerates $2^{d_k}$ patterns per symbol, $F_{\mathrm{ML}}(k)\approx4\cdot2^{d_k}$ flops, which is exponential in the degree (it can be reduced to $O(d_k)$ per symbol after sorting the $2^{d_k}$ mean levels once, at a set-up cost of $O(d_k2^{d_k})$). It needs no messages. \emph{Majority fusion} adds $2d_k+2e_k$ flops for the vote counting and $2e_k$ one-bit messages. \emph{CTA-LMS} has the same cost and traffic as the proposed ATC. \emph{Centralized ZF} costs $2N^3$ flops once per frame to invert $\hat{\bm\Xi}$ and $2N^2+N$ flops per symbol at the fusion center, and it needs $N\bar h$ scalar transmissions per symbol to collect the powers, where $\bar h$ is the mean hop distance to the fusion center. \emph{Centralized composite ML} needs about $4N\,2^{N}$ flops per symbol at the fusion center.

Table~\ref{tab:complexity} lists the counts and their values for the simulated networks ($N=10$, mean degree $5.2$, $\bar e=9.0$, $I=200$).
\begin{table*}[t]
\caption{Complexity per data symbol. Numerical values: mean over random admissible networks with $N=10$ and $I=200$. Local ML values are per node, centralized values are the load of the fusion center.}
\label{tab:complexity}
\centering\footnotesize
\begin{tabular}{lcccc}
\hline
Scheme & Flops (per node, per symbol) & Scalars sent per symbol & Flops, $N=10$ & Scalars, $N=10$\\
\hline
Local ML (non-cooperative) & $\approx4\cdot2^{d_k}$ & $0$ & $3.1\times10^{2}$ & $0$\\
Local ML + majority vote & $\approx4\cdot2^{d_k}+2d_k+2e_k$ & $2e_k$ (bits) & $3.4\times10^{2}$ & $18$ bits\\
CTA diffusion (LMS) & $I(8d_k+4e_k+1)$ & $2Ie_k$ & $1.57\times10^{4}$ & $3.6\times10^{3}$\\
\textbf{Proposed ATC} & $I(8d_k+4e_k+3)$ & $2Ie_k$ & $1.61\times10^{4}$ & $3.6\times10^{3}$\\
Proposed ATC + tracking & $I(8d_k+4e_k+3)+6(d_k+2)$ & $2Ie_k$ & $1.62\times10^{4}$ & $3.6\times10^{3}$\\
Centralized ZF (fusion center) & $2N^2+N$ (+$2N^3$ per frame) & $N\bar h$ to the center & $2.1\times10^{2}$ & $11.4$ in total\\
Centralized composite ML (fusion center) & $\approx4N\,2^{N}$ & $N\bar h$ to the center & $4.1\times10^{4}$ & $11.4$ in total\\
\hline
\end{tabular}
\end{table*}

\subsection{Discussion}
\begin{figure*}[t]
\centering
\includegraphics[width=0.78\textwidth]{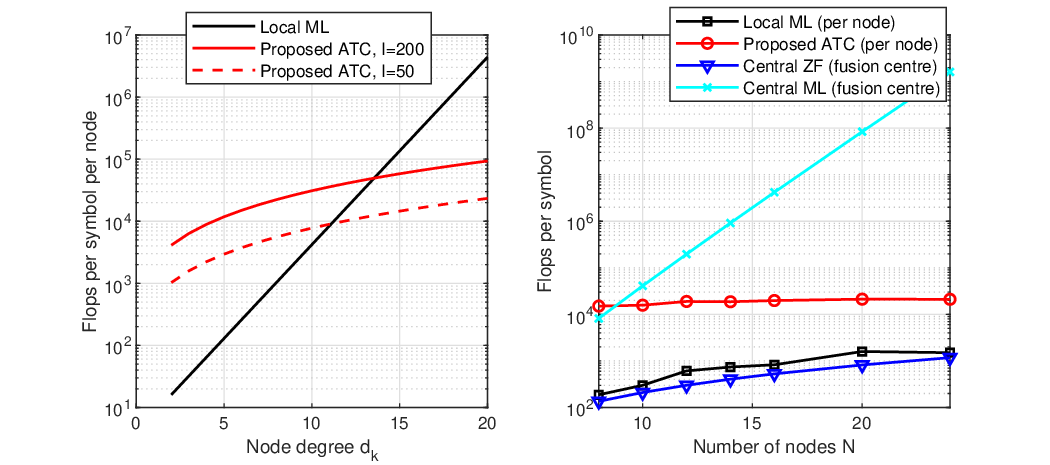}
\caption{Complexity. (a) Flops per symbol and node versus node degree (analytic, with $e_k=0.4\,d_k(d_k-1)/2$). (b) Load versus network size: per-node load of local ML and of the proposed ATC (measured networks, $I=200$), and load of the fusion center of the centralized schemes.}
\label{fig:complexity}
\end{figure*}

Figure~\ref{fig:complexity}(a) shows that the load of the proposed scheme grows only polynomially in the degree, whereas local ML is exponential. With $I=200$ the two curves cross near $d_k\approx14$ ($d_k\approx11$ to $12$ for $I=50$), so at the densities simulated here (mean degree $5$ to $6.6$) local ML is cheaper in flops, but it is useless in accuracy (Section~\ref{sec:sim}). Figure~\ref{fig:complexity}(b) shows that the per-node load of the diffusion is practically flat in $N$ (from $1.6\times10^4$ flops at $N=8$ to $2.2\times10^4$ at $N=24$, the growth being due to the slowly growing degree), while the fusion-center load of centralized ZF grows as $N^2$ and that of centralized composite ML as $N2^N$, reaching $1.6\times10^9$ flops per symbol at $N=24$. The price of the distributed solution is communication: with $I=200$ each node sends about $3.6\times10^3$ scalars per symbol at $N=10$ ($5.5\times10^3$ at $N=24$), against $11$ to $40$ scalar transmissions per symbol for centralized ZF in total. The traffic is local, needs no routing to a fusion center, and scales with the iteration count, so reducing $I$ is the main lever (Fig.~\ref{fig:conv} shows the corresponding accuracy cost). The proposed scheme therefore trades communication and local computation for the absence of a fusion center, a per-node cost independent of $N$, and a BER that is better than centralized ZF in the regime of interest.

\section{Simulation Results}\label{sec:sim}
\subsection{Setup and baselines}
Unless stated otherwise, $N=10$ nodes are placed uniformly in the unit square, two nodes are neighbors if their distance is at most $0.55$, the path-loss exponent is $2$ with reference distance $0.25$, and the reciprocal links are Rician with $K=3$. The residual self-interference is $-10$~dB relative to the mean neighbor link power, $P_0=0.2$, $P_1=1$, the receiver noise has power $\sigma^2=P_1/\mathrm{SNR}$ with $\mathrm{SNR}=10$~dB, the external interference has power $0.5\sigma^2$, $\Ns=2000$, $\Tp=80$ and $\Td=100$. The diffusion uses $\eta=1.8$ and $I=200$, and the tracking uses $\gamma=0.05$ with blocks of $10$ symbols. Networks are drawn by rejection sampling and are kept only if they satisfy Assumption~\ref{as:local}, have minimum degree $2$ and $\mathrm{cond}(\bm\Xi)\le30$; about $5$ draws are needed on average at $N=10$. Every point is the average over $30$ random networks and frames, about $1.5\times10^5$ detected bits, so BER values below roughly $10^{-4}$ are not resolved, and points without any error are omitted in the logarithmic plots. The sample powers are generated exactly from the complex Wishart law via the Bartlett decomposition~\cite{goodman1963}, which preserves the cross-node correlation of Remark~\ref{rem:dep}, and the generator was validated against a brute-force waveform simulation.

We compare the proposed scheme with five baselines: (i) \emph{local ML}~\eqref{P2} without cooperation; (ii) \emph{local ML with majority-vote fusion} of the hard decisions of the listeners of the same bit; (iii) \emph{CTA diffusion with a plain LMS step}, with the same weights and message pattern; (iv) \emph{centralized ZF}, the consensus limit of Theorem~\ref{thm:fp}; (v) \emph{centralized composite ML} (exhaustive search, used for $N\le12$). The theoretical curve is the approximation of Corollary~\ref{cor:ber}.

\subsection{BER versus SNR}
\begin{figure}[t]
\centering
\includegraphics[width=\columnwidth]{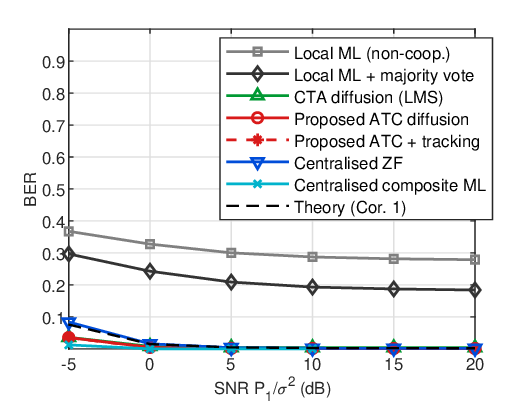}
\caption{BER versus SNR ($\Ns=2000$, $N=10$, $30$ networks).}
\label{fig:snr}
\end{figure}

Figure~\ref{fig:snr} shows the BER versus SNR. Non-cooperative detection fails: the BER of local ML is between $0.27$ and $0.36$, since a single power measurement cannot separate the $2^{d_k}$ patterns of its neighbors, and majority voting only reduces it to $0.18$ to $0.29$. All diffusion schemes are about two orders of magnitude better. The proposed ATC reaches $4.5\times10^{-3}$ at $0$~dB, $1.0\times10^{-3}$ at $5$~dB and $6\times10^{-4}$ at $10$~dB, against $5.7\times10^{-3}$ for CTA-LMS at $10$~dB, which levels off at $5.5\times10^{-3}$; the normalized Fisher-scoring step is thus about $10$ times better than the plain LMS step at high SNR. The ATC also beats centralized ZF over the whole range ($1.1\times10^{-3}$ at $10$~dB, $1.3\times10^{-2}$ at $0$~dB), because the box constraint is used by the diffusion and not by ZF. Centralized composite ML is the best ($2\times10^{-4}$ at $0$~dB, no error observed from $5$~dB on) but has exponential complexity. The curves saturate at high SNR because the interference between neighbors, not the noise, limits the accuracy, and the saturation level is set by $\Ns$. The proposed scheme with perfect parameters is practically identical to the one with estimated parameters, so the estimation error is not the bottleneck, and the tracking step gives no visible gain.

\subsection{BER versus the number of samples}
\begin{figure}[t]
\centering
\includegraphics[width=\columnwidth]{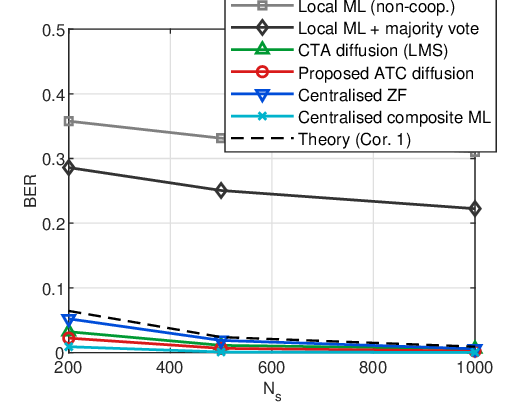}
\caption{BER versus the number of samples per symbol $\Ns$ (SNR $=10$~dB, $N=10$).}
\label{fig:ns}
\end{figure}

Figure~\ref{fig:ns} shows the BER versus $\Ns$ at $10$~dB. For $\Ns\le2000$ the proposed ATC is the best distributed scheme and outperforms centralized ZF: $2.2\times10^{-2}$ against $5.1\times10^{-2}$ at $\Ns=200$, and $1.7\times10^{-3}$ against $5.6\times10^{-3}$ at $\Ns=1000$. Above $\Ns\approx3000$ the ZF solution, whose BER falls as $Q(c\sqrt{\Ns})$ and reaches $10^{-4}$ at $\Ns=5000$, becomes better, while the ATC levels off at $3\times10^{-4}$. This floor is also present with perfect parameters and is due to the finite number of iterations (Fig.~\ref{fig:conv}), not to estimation errors. The analytical approximation of Corollary~\ref{cor:ber} follows the slope of centralized ZF with perfect parameters but overestimates its BER by a factor of up to $1.8$ for $\Ns\le2000$ ($1.6\times10^{-3}$ against $9\times10^{-4}$ at $\Ns=2000$), because it neglects the cross-node covariance and averages the mean power over the bits, so it is a conservative design tool. Cooperation by majority voting hardly helps even at $\Ns=10^4$ ($0.11$).

\subsection{Convergence}
\begin{figure}[t]
\centering
\includegraphics[width=\columnwidth]{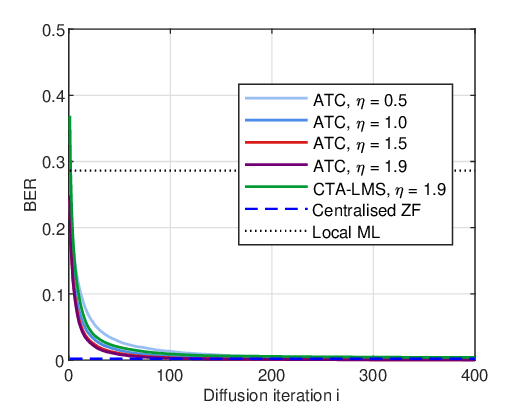}
\caption{BER versus diffusion iteration for several step sizes ($\Ns=2000$, $10$~dB). Horizontal lines: centralized ZF and local ML.}
\label{fig:conv}
\end{figure}

Figure~\ref{fig:conv} shows the BER versus the iteration index for several step sizes. All ATC curves are monotonically decreasing, and larger steps are faster: after $50$ iterations the BER is $2.8\times10^{-2}$ for $\eta=0.5$ and $8.4\times10^{-3}$ for $\eta=1.9$, and after $200$ iterations it is $4.8\times10^{-3}$ and $7.2\times10^{-4}$. With $\eta\in[1.5,1.9]$ the ATC drops below the centralized ZF BER ($1.3\times10^{-3}$) after about $200$ iterations and reaches $1.5$ to $1.7\times10^{-4}$ after $400$. The CTA-LMS recursion with the same weights is slower and still at $2.9\times10^{-3}$ after $400$ iterations. The result agrees with Proposition~\ref{prop:conv}: the recursion is stable for every $\eta\in(0,2)$, and the speed is governed by the smallest eigenvalue of $\mathrm{diag}(d_l)^{-1}\bm\Xi^T\bm D^{-2}\bm\Xi$, which makes the networks with a poorly conditioned $\bm\Xi$ the slowest and determines the iteration budget.

\subsection{Parameter estimation}
\begin{figure*}[t]
\centering
\includegraphics[width=0.78\textwidth]{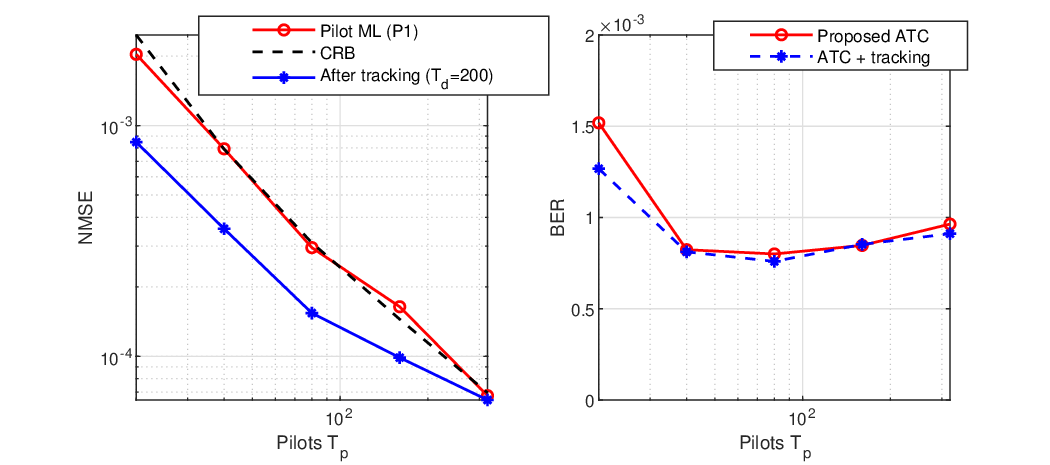}
\caption{Left: NMSE of the local parameter estimates versus the number of pilots, with the Cram\'er--Rao bound. Right: BER of the proposed scheme without and with tracking ($\Td=200$, $16$ networks).}
\label{fig:est}
\end{figure*}

Figure~\ref{fig:est} (left) shows the NMSE of the pilot estimator~\eqref{P1} versus $\Tp$ together with the Cram\'er--Rao bound of Proposition~\ref{prop:crb}. The estimator follows the bound over the whole range: $2.1\times10^{-3}$ against $2.4\times10^{-3}$ at $\Tp=20$, $2.9\times10^{-4}$ against $3.2\times10^{-4}$ at $\Tp=80$ and $7.5\times10^{-5}$ against $7.2\times10^{-5}$ at $\Tp=320$. At small $\Tp$ it lies slightly below the bound, which is possible because the non-negativity constraint makes it biased and the bound only holds for unbiased estimators. The decision-directed tracking with $\Td=200$ reduces the NMSE most when the pilots are short ($8.9\times10^{-4}$ at $\Tp=20$) and little when they are long. The BER (right) is however almost the same with and without tracking ($5\times10^{-4}$ to $1.3\times10^{-3}$ for both); the differences are within the statistical fluctuation of the $1.8\times10^{5}$ bits per point, so the tracking is useful only to follow slowly varying links, not to shorten the pilot phase.

\subsection{Number of nodes}
\begin{figure}[t]
\centering
\includegraphics[width=\columnwidth]{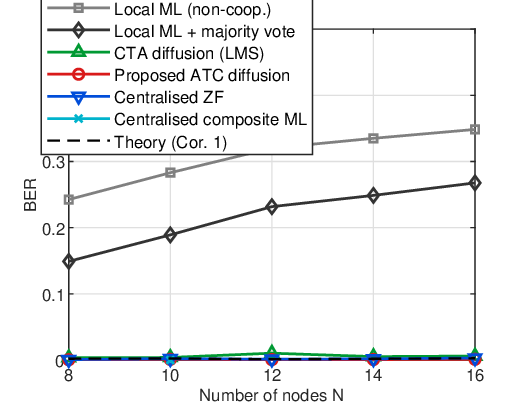}
\caption{BER versus the number of nodes ($\Ns=2000$, $10$~dB, mean degree between $4.8$ and $6.3$).}
\label{fig:nodes}
\end{figure}

Figure~\ref{fig:nodes} varies $N$ from $8$ to $16$ with a mean degree between $4.8$ and $6.3$. The proposed ATC is practically independent of $N$ ($6\times10^{-4}$ to $1.5\times10^{-3}$), in line with the per-node cost of Section~\ref{sec:complexity}. Local ML and majority voting get worse as the degree grows ($0.24$ to $0.34$ and $0.15$ to $0.26$), and CTA-LMS degrades from $2.8\times10^{-3}$ at $N=10$ to $1.2\times10^{-2}$ at $N=16$, whereas the ATC does not. Centralized composite ML (exhaustive) is shown up to $N=12$ only, where no errors were observed in a few $10^{5}$ bits.

\subsection{Summary}
At $10$~dB and $\Ns=2000$ the proposed ATC attains $6\times10^{-4}$, which is $2$ times better than centralized ZF, $10$ times better than CTA-LMS and about $500$ times better than non-cooperative local ML, with a per-node cost of about $1.6\times10^{4}$ flops and $3.6\times10^{3}$ scalars per symbol, independent of $N$. Its remaining gap to the centralized composite ML, which has exponential complexity, is the price of the distributed relaxation; the main limitations are the iteration budget needed for convergence and the dependence on well-conditioned link-power matrices (cond$(\bm\Xi)\le30$ in these simulations).

\section{Conclusion}\label{sec:conclusion}
We considered a sensor network in which every node simultaneously sends its own bits to its neighbors by noise-power modulation, with unknown link gains, residual self-interference and out-of-neighborhood interference. Because the received sample power is Gamma distributed, the problem becomes a non-coherent joint channel estimation and data detection problem, with node-specific, partially overlapping unknowns and consensus constraints on the shared bits. We solved it with an adapt-then-combine diffusion that uses a normalized Fisher-scoring step and per-bit Metropolis combination over the overlap sets. The recursion converges if and only if the link-power matrix is nonsingular, and its consensus limit is the centralized zero-forcing solution. We also gave an approximate BER and a Cram\'er--Rao bound for the local parameters. The per-node load depends only on the local density, not on $N$ or $\Ns$, whereas centralized detection needs a fusion center whose load grows as $N^2$ (zero-forcing) or $N2^N$ (composite ML).

In simulations the proposed scheme reduced the BER of non-cooperative detection by about two to three orders of magnitude, was about ten times better than a plain-LMS diffusion, and outperformed centralized zero-forcing for $\Ns\lesssim2000$, because the box constraint adds information that zero-forcing ignores. The pilot estimator was close to the Cram\'er--Rao bound, and the BER did not depend on the number of nodes at a fixed mean degree. The limitations are the communication cost, about $3.6\times10^3$ scalars per node and symbol for $200$ iterations, a BER floor that is set by the iteration budget at large $\Ns$, the need for a well-conditioned link-power matrix and locally connected listener subgraphs, and a reliable low-rate control channel for the exchange of soft estimates.

Future work includes asynchronous symbol timing, unreliable or quantized exchange, warm starts and adaptive steps to reduce the number of iterations, correlated sensor data modeled as a graph signal, the case of disconnected listener subgraphs, and experimental validation on software-defined radios.


\begin{thebibliography}{99}

\bibitem{jamshed2022} M. A. Jamshed, K. Ali, Q. H. Abbasi, M. A. Imran, and M. Ur Rehman, ``Challenges, applications, and future of wireless sensors in Internet of Things: A review,'' \emph{IEEE Sensors J.}, vol. 22, no. 6, pp. 5482--5494, 2022.

\bibitem{viswanathan1997} R. Viswanathan and P. K. Varshney, ``Distributed detection with multiple sensors---Part I: Fundamentals,'' \emph{Proc. IEEE}, vol. 85, no. 1, pp. 54--63, Jan. 1997.

\bibitem{chamberland2003} J.-F. Chamberland and V. V. Veeravalli, ``Decentralized detection in sensor networks,'' \emph{IEEE Trans. Signal Process.}, vol. 51, no. 2, pp. 407--416, Feb. 2003.

\bibitem{chen2006} B. Chen, L. Tong, and P. K. Varshney, ``Channel-aware distributed detection in wireless sensor networks,'' \emph{IEEE Signal Process. Mag.}, vol. 23, no. 4, pp. 16--26, Jul. 2006.

\bibitem{kar2009} S. Kar and J. M. F. Moura, ``Distributed consensus algorithms in sensor networks with imperfect communication: Link failures and channel noise,'' \emph{IEEE Trans. Signal Process.}, vol. 57, no. 1, pp. 355--369, 2009.

\bibitem{braca2008} P. Braca, S. Marano, and V. Matta, ``Enforcing consensus while monitoring the environment in wireless sensor networks,'' \emph{IEEE Trans. Signal Process.}, vol. 56, no. 7, pp. 3375--3380, Jul. 2008.

\bibitem{barbarossa2013} S. Barbarossa, S. Sardellitti, and P. Di Lorenzo, ``Distributed detection and estimation in wireless sensor networks,'' in \emph{E-Reference Signal Processing}, R. Chellappa and S. Theodoridis, Eds. Elsevier, 2013, arXiv:1307.1448.

\bibitem{nurellari2016} E. Nurellari, D. McLernon, and M. Ghogho, ``Distributed two-step quantized fusion rules via consensus algorithm for distributed detection in wireless sensor networks,'' \emph{IEEE Trans. Signal Inf. Process. Netw.}, vol. 2, no. 3, 2016, doi: 10.1109/TSIPN.2016.2549743.

\bibitem{lopes2008diffusion} C. G. Lopes and A. H. Sayed, ``Diffusion least-mean squares over adaptive networks: Formulation and performance analysis,'' \emph{IEEE Trans. Signal Process.}, vol. 56, no. 7, pp. 3122--3136, Jul. 2008.

\bibitem{cattivelli2010diffusion} F. S. Cattivelli and A. H. Sayed, ``Diffusion LMS strategies for distributed estimation,'' \emph{IEEE Trans. Signal Process.}, vol. 58, no. 3, pp. 1035--1048, Mar. 2010.

\bibitem{sayed2014adaptation} A. H. Sayed, ``Adaptation, learning, and optimization over networks,'' \emph{Found. Trends Mach. Learn.}, vol. 7, no. 4--5, pp. 311--801, 2014.


\bibitem{sayed2014proc} A. H. Sayed, ``Adaptive networks,'' \emph{Proc. IEEE}, vol. 102, no. 4, pp. 460--497, Apr. 2014.


\bibitem{tu2012} S.-Y. Tu and A. H. Sayed, ``Diffusion strategies outperform consensus strategies for distributed estimation over adaptive networks,'' \emph{IEEE Trans. Signal Process.}, vol. 60, no. 12, pp. 6217--6234, Dec. 2012.

\bibitem{abdolee2015} R. Abdolee, B. Champagne, and A. H. Sayed, ``Diffusion adaptation over multi-agent networks with wireless link impairments,'' arXiv:1507.05228, 2015.

\bibitem{marano2018} S. Marano and A. H. Sayed, ``Detection under one-bit messaging over adaptive networks,'' arXiv:1803.06725, 2018.

\bibitem{plata2015} J. Plata-Chaves, N. Bogdanovi\'c, and K. Berberidis, ``Distributed diffusion-based LMS for node-specific adaptive parameter estimation,'' \emph{IEEE Trans. Signal Process.}, 2015, arXiv:1408.3354.

\bibitem{hou2023} X. Hou, H. Zhao, and X. Long, ``Graph diffusion kernel maximum correntropy criterion over sensor network and its performance analysis,'' \emph{IEEE Sensors J.}, 2023.

\bibitem{zayyani2016cl} H. Zayyani \emph{et al.}, ``A distributed 1-bit compressed sensing algorithm robust to impulsive noise,'' \emph{IEEE Commun. Lett.}, vol. 20, no. 6, pp. 1132--1135, 2016.


\bibitem{sharma2020} A. Sharma and S. Chauhan, ``Sensor fusion for distributed detection of mobile intruders in surveillance wireless sensor networks,'' \emph{IEEE Sensors J.}, vol. 20, no. 24, pp. 15224--15231, 2020.

\bibitem{zayyani2016double} H. Zayyani, F. Haddadi, and M. Korki, ``Double-detector for sparse signal detection from one-bit compressed sensing measurements,'' arXiv:1607.00494, 2016.





\bibitem{basar2023noise} E. Basar, ``Noise modulation,'' arXiv:2312.13794, Dec. 2023.


\bibitem{alshawaqfeh2024}
M.~K. Alshawaqfeh, O.~S. Badarneh, Y.~H. Al-Badarneh, M.~T. Dabiri, and M.~O. Hasna, ``Thermal noise modulation: Optimal detection and performance analysis,'' \emph{IEEE Commun. Lett.}, vol.~28, no.~12, pp. 2930--2934, Dec. 2024.

\bibitem{yapici2025jeih} E. Yapici, Y. I. Tek, M. E. Pihtili, M. C. Ilter, and E. Basar, ``Noise modulation over wireless energy transfer: JEIH-NoiseMod,'' \emph{IEEE Wireless Commun. Lett.}, 2025, doi: 10.1109/LWC.2025.3579069.

\bibitem{bilgin2026ternary} A. Bilgin, E. Yap{\i}c{\i}, Y. I. Tek, and E. Basar, ``Ternary noise modulation,'' arXiv:2604.15139, 2026.

\bibitem{anjos2025}
A.~A. dos Anjos and H.~S. Silva, ``On-off digital noise modulation,'' \emph{IEEE Wireless Commun. Lett.}, vol.~14, no.~11, pp. 3595--3599, Nov. 2025.













\bibitem{zayyani2026ssnm}
H. Zayyani, M. Salman, F.~A.~P. de Figueiredo, and R.~A.~A. de Souza, ``Spread-spectrum noise modulation: Detection and analysis,'' \emph{IEEE Commun. Lett.}, vol.~30, pp. 1106--1110, 2026.

\bibitem{zayyani2026mimonoise} H. Zayyani \emph{et al.}, ``Channel estimation and data detection in MIMO noise communications,'' manuscript under revision, 2026.


\bibitem{yapici2025nd}
E. Yapici, Y.~I. Tek, and E. Basar, ``Noise-domain non-orthogonal multiple access,'' \emph{IEEE Open J. Commun. Soc.}, vol.~6, pp. 8410--8421, 2025.


\bibitem{ZayyWCL26}
H. Zayyani et al.,
\newblock ``A generalized framework for quadratic noise modulation using non-Gaussian distributions,''
\newblock {\em IEEE Wireless Commun. Lett.}, vol. 15, 2026.

\bibitem{Zayy26_OJCOMS}
H. Zayyani et al.,
\newblock ``3D 8-ary noise modulation using Bayesian- and kurtosis-based detectors,''
\newblock {\em IEEE Open J. Commun. Soc.}, 2026.

\bibitem{Zayy26_16ary_CL}
H. Zayyani, et al
\newblock ``Composite Generalized Quadratic Noise Modulation via Signal Addition: Towards Higher Dimensional Noise Modulations,''
\newblock {\em IEEE Commun. Letters}, 2026.

\bibitem{Alsh26_IoT}
M. K. Alshawaqfeh, Y. H. Al-Badarneh, O. S. Badarne, M. O. Hasna, T. M. Khattab,
``M -Ary Thermal Noise Modulation (M-TNM): Optimal Detection and Performance Analysis,''
\emph{IEEE Internet of Things Journal}, vol. 13, no. 15,
pp. 33269--33279, Aug. 2026.

\bibitem{dasilva2025}
H.~T.~P. da Silva, H.~S. Silva, F.~A.~P. de Figueiredo, A.~A. dos Anjos, and R.~A.~A. de Souza, ``A survey on noise-based communication,'' arXiv:2511.04011, Nov. 2025.






\bibitem{nazer2007computation} B. Nazer and M. Gastpar, ``Computation over multiple-access channels,'' \emph{IEEE Trans. Inf. Theory}, vol. 53, no. 10, pp. 3498--3516, Oct. 2007.

\bibitem{xiao2004} L. Xiao and S. Boyd, ``Fast linear iterations for distributed averaging,'' \emph{Syst. Control Lett.}, vol. 53, no. 1, pp. 65--78, Sep. 2004.

\bibitem{goodman1963} N. R. Goodman, ``Statistical analysis based on a certain multivariate complex Gaussian distribution (an introduction),'' \emph{Ann. Math. Statist.}, vol. 34, no. 1, pp. 152--177, Mar. 1963.

\bibitem{kay1993} S. M. Kay, \emph{Fundamentals of Statistical Signal Processing: Estimation Theory}. Englewood Cliffs, NJ, USA: Prentice-Hall, 1993.
\end{thebibliography}
\end{document}